\documentclass[runningheads]{llncs}

\usepackage[T1]{fontenc}
\usepackage[utf8]{inputenc}
\usepackage{graphicx}
\usepackage{comment}
\usepackage{multirow}
\usepackage{float}
\usepackage{booktabs} 
\usepackage{xcolor}
\usepackage{makecell}
\usepackage{subcaption}
\usepackage{xstring}
\usepackage{siunitx}
\usepackage{soul}
\usepackage{colortbl}
\usepackage{tabularx}
\usepackage{enumitem}
\usepackage{graphicx}
\usepackage{array}
\usepackage[compatibility=false]{caption}

\usepackage{ragged2e}
\newcolumntype{L}[1]{>{\RaggedRightight\arraybackslash}p{#1}}

\usepackage{pifont}
\usepackage[dvipsnames]{xcolor}

\newcommand{\Yes}{{\color{Green}\ding{51}}~Yes}
\newcommand{\No}{{\color{Red}\ding{55}}~No}

\usepackage{todonotes}
\usepackage{hyperref}
\usepackage{array} 

\newcommand{\A}[1]{~\underline{#1}}
\usepackage{xspace}
\newcommand{\akgam}{\textsf{AKGAM}\xspace}

 \let\oldtextcolor\textcolor
\renewcommand{\textcolor}[2]{
\IfStrEq{#1}{blue}{#2}{\oldtextcolor{#1}{#2}}
 }

\begin{document}
\title{\akgam: A Public Dataset of\A{A}nnotations and\A{K}nowledge\A{G}raph for\A{A}ircraft\A{M}aintenance}
\titlerunning{\akgam: Annotations and Knowledge Graph for Aircraft Maintenance}

\author{Ameneh Naghdipour\inst{1}\orcidID{0000-0001-9961-4819} \and
Benno Kruit\inst{2}\orcidID{0000-0002-0228-4823} \and
Stefan Schlobach\inst{1}\orcidID{0000-0002-3282-1597}\and Jieying Chen\inst{1}\orcidID{0000-0002-2497-645X}}

\institute{
Vrije Universiteit Amsterdam, De Boelelaan 1111, 1081 HV Amsterdam, Netherlands \\
\email{\{a.naghdipour, j.y.chen, k.s.schlobach\}@vu.nl}
\and
Amsterdam UMC, location AMC, Meibergdreef 9, 1105 AZ Amsterdam, Netherlands \\
\email{b.b.kruit@amsterdamumc.nl}
}

\authorrunning{A. Naghdipour et. al}

\maketitle              
\begin{abstract}
Cyber-Physical Systems (CPSs) are critical in domains such as aviation, manufacturing, and transportation, yet fault diagnosis remains difficult due to fragmented documentation and heterogeneous data sources. Knowledge Graphs (KGs) offer a principled way to integrate such information, but progress is limited by the lack of public resources: only a single CPS KG exists, and it does not contain an ontology schema, provenance, or integration of diagnostic evidence.
We introduce \akgam, a publicly available resource designed to address these gaps. \akgam includes:
(i) an LLM-assisted, manually verified annotated corpus of aircraft maintenance logbooks;
(ii) an ontology-governed, provenance-rich fault-diagnosis KG built from publicly available datasets, developed and validated with CPS domain experts; and
(iii) a set of competency questions (CQs) that formalize core diagnostic and troubleshooting tasks.
\akgam provides triple-level provenance, a reproducible population pipeline, and a lightweight CQ execution interface. By offering the first CPS KG with full schema governance and end-to-end provenance, \akgam enables systematic development and benchmarking of KG-based diagnostic methods under realistic CPS conditions.

\end{abstract}

\noindent \textbf{Resource type}: Annotated corpus, Knowledge graph

\noindent \textbf{License}: CC BY 4.0 International

\noindent \textbf{DOI}~(Annotated corpus): \href{https://doi.org/10.5281/zenodo.17815628}{https://doi.org/10.5281/zenodo.17815628}

\noindent \textbf{URL}~(Ontology): \url{https://w3id.org/ZorroOntology/}

\noindent \textbf{URL}~(Code + KG): \url{https://github.com/kai-vu/zorro}

\section{Introduction}

\textit{Cyber-Physical Systems} (CPSs) form the backbone of modern society, powering critical domains such as aviation, transportation, manufacturing, and energy infrastructures. 
Fault diagnosis, the process of identifying the root cause of a system failure, is essential for maintaining the reliability, safety, and economic viability of CPSs.
When failures occur, organizations must rapidly restore normal operation to reduce downtime, prevent cascading effects, and avoid financial and reputational loss.

Despite its societal importance, fault diagnosis in real-world CPS settings remains highly challenging. 
Service engineers often struggle to locate the information relevant to a specific failure. Documentation is typically \textit{lengthy}, \textit{heterogeneous}, \textit{fragmented across multiple sources}, and \textit{unstructured}, making it difficult to extract the precise piece of knowledge needed during troubleshooting. 
Moreover, \textit{rare or emerging problems} are frequently under-documented, leaving engineers without actionable guidance for uncommon faults. 
Together, these obstacles slow down failure response, increase operational costs, and hinder the development of intelligent diagnostic support tools.

These challenges are well aligned with the strengths of \textit{Knowledge Graphs} (KGs). 
By integrating heterogeneous and fragmented maintenance information into a unified structured representation, KGs offer a coherent view of components, problems, procedures, and their relations. 
This facilitates efficient information retrieval and supports reasoning over implicit dependencies, such as fault--symptom relationships.
Reflecting this promise, a growing body of research has investigated KG-based methods for CPS diagnostics~\cite{ref_Chen2023,ref_Chen2022,Deng2022ResearchOE,ref_Tang2023,Wang2022ConstructionAA,Zhou2022LeveragingOC,Yang2020SteamTurbine}. 
Existing work highlights how ontology-driven reasoning, KG embeddings, and hybrid symbolic--neural approaches can assist in tasks such as fault localisation, root-cause analysis, and maintenance decision support.

However, progress in this direction is fundamentally limited by the lack of \textit{publicly available} resources. 
Existing industrial KGs cannot be released due to strict confidentiality constraints. 
At the same time, although several public datasets exist for the aircraft maintenance domain, none provide (i) a structured, reusable KG, (ii) an annotated corpus suitable for KG population, nor (iii) an evaluation framework for diagnostic reasoning. 
This limits reproducibility and slowing scientific progress.

We directly addresses these gaps by introducing \akgam, a reusable fault-diagnosis KG and an annotated corpus, based on publicly available datasets within the aircraft maintenance domain~\cite{akhbardeh2020maintnet}. 
\akgam integrates diverse structured and unstructured public sources (including maintenance manuals, part catalogs, and technician logbooks) into a coherent KG grounded in an ontology schema validated by CPS experts of industrial partners~\cite{pour2024knowledge}. 
The construction pipeline records triple-level provenance for full traceability. 
In addition, we provide a set of \textit{Competency Questions} (CQs) that operationalise core diagnostic, troubleshooting, and part-sourcing tasks as executable evaluation targets.
\textcolor{blue}{\akgam thus provides an end-to-end, reusable ecosystem that enables researchers and engineers to \textit{test}, \textit{compare}, and \textit{benchmark} their methodologies. In particular, the annotated corpus can support the evaluation of NLP methods for entity extraction, as well as KG construction.
The KG can be leveraged for a wide range of tasks, including link prediction, KG and entity summarization, question answering, and so on. In addition, the methodological components such as upper-level ontology and CQs for KG construction, annotation pipeline, concept extraction, entity linking, and provenance tracking are domain-agnostic.}

Our contributions are as follows: 
(1) an \textit{LLM-assisted, manually verified annotated corpus} of aircraft maintenance logbooks suitable for KG population and ontology comparison; 
(2) a \textit{public, reusable fault-diagnosis Knowledge Graph} grounded in an industry-informed ontology and enriched with triple-level provenance, constructed from publicly available datasets including MaintNet~\cite{akhbardeh2020maintnet}; 
(3) a set of CQs capturing core diagnostic and part-sourcing tasks; 
(4) an \textit{empirical benchmarking study} comparing CQ answers over the KG with KG-augmented LLM baselines; and 
(5) a \textit{complete reproducibility ecosystem} featuring data dumps, population scripts, SPARQL templates, and a lightweight CQ execution interface. All resources are publicly released online.\footnote{\url{https://github.com/kai-vu/zorro}}%
\footnote{\url{https://kai-vu.github.io/zorro/query.html}}

\section{Related Work}

\begin{table}[!tb]
\centering
\renewcommand{\arraystretch}{1.3}
\scriptsize
\caption{Summary of publicly available CPS datasets for fault diagnosis.}
\label{tab:maintie_summary}
\resizebox{\textwidth}{!}{%
\begin{tabular}{
  >{\raggedright\arraybackslash}p{2.8cm}|
  >{\raggedright\arraybackslash}p{2.5cm}|
  >{\raggedright\arraybackslash}p{4.2cm}|
  >{\raggedright\arraybackslash}p{4.0cm}}
\toprule
\textbf{Dataset} & \textbf{Machine / Domain} & \textbf{Content} &
\textbf{Annotation Scale (Manual / Automated)} \\
\midrule

MaintIE: Maintenance Work Orders~\cite{bikaun2024maintie} &
Heavy mobile equipment, rail systems, infrastructure assets &
Short descriptions of problems, actions, or problem–action pairs. Many entries use generic maintenance terms (e.g., not working, fault, error, repair). &
1{,}076 manually annotated texts;  
7{,}000 automatically annotated (DL pre-annotation with SpERT~\cite{ref_Eberts2019}+ manual validation) \\
\hline

CFDK: Maintenance logbooks~\cite{chen2021compressor} &
Industrial compressor plant &
Problem reports with associated communication (dispatch, QA, procurement, design coordination, vendor-quality issues), along with occasional entries describing planned actions. &
6{,}196 manually annotated Chinese records;  
No large-scale automated annotation \\
\hline

OMIn: FAA maintenance records~\cite{mealey2025trusted} &
US Federal Aviation Administration &
Maintenance records with entity and relation annotations for aircraft components and events. &
100 manually annotated records;  
No large-scale automated annotation \\
\hline

\rowcolor[HTML]{F2F2F2}
\textbf{\akgam: Maintenance logbooks (Ours)} &
\textbf{Commercial aircraft engines} &
\textbf{Each record contains a clearly defined problem–action pair with specific, well-scoped descriptions.} &
\textbf{500 manually annotated records;}  
\textbf{5{,}669 automatically annotated (LLM pre-annotation + manual validation)} \\
\bottomrule
\end{tabular}
}
\end{table}

Research on CPS maintenance spans predictive maintenance, maintenance strategy optimisation, and remaining useful life estimation. Consequently, many publicly released CPS datasets focus on sensor-based measurements collected from physical components~\cite{ref_journal1,ref_data1,ref_data2,ref_data3}, as also summarised in~\cite{jovicic2023publicly}.
In contrast, our work focuses on fault diagnosis, which is performed after a malfunction occurs and requires textual evidence such as maintenance reports, logbooks, manuals, and expert-written documentation. Such text-based datasets are far more difficult to obtain, as industrial reports are typically confidential. 
As a result, prior research 
frequently relies on non-public industrial datasets, especially in aircraft applications~\cite{ref_Xie2025,ref_Zhang2021,ref_Tang2022,ref_Tang2023,ref_Peng2024}, limiting reproducibility and 
reuse.
We conducted a review of publicly available annotated corpus and openly released KGs pertinent to CPS fault diagnosis. Our findings are detailed in the following two parts.


\subsection{Annotated Datasets for CPSs Fault Diagnosis.} 
Specifically focusing on public CPS annotated datasets tailored for fault diagnosis, our literature review findings are presented in Table~\ref{tab:maintie_summary}. 
This table provides key features of each dataset, including the target machines or domain, the content, the size of the manual and large-scale annotations, and the large-scale annotation method.
The MaintIE dataset~\cite{bikaun2024maintie}, focusing on general information extraction from maintenance work orders across heavy infrastructure industries, comprises 1{,}076 manually annotated texts, expanded to 7{,}000 via deep-learning-based pre-annotation and manual correction.
A substantial proportion of entries describe only a fault or only a corrective action rather than an explicit problem--action pair, hindering clear fault-to-action linkage. Fault descriptions are often generic (e.g., \texttt{not working}) and actions coarse-grained, which limits their usefulness for detailed diagnostic reasoning. Moreover, MaintIE’s fine-grained, partially overlapping label set (e.g., \texttt{repair} vs.\ \texttt{service}) complicates consistent annotation and reuse across domains.
In contrast, the CFDK dataset~\cite{chen2021compressor} 
provides 6{,}196 expert-annotated records, but its applicability is constrained in several ways. First, all entries and labels are in Chinese. Second, the dataset’s descriptions typically combine a problem report with various forms of administrative or operational communication—such as dispatch notes, 
procurement issues, design coordination, or vendor-quality observations—which reduces the clarity of the core fault information. In addition, some records include 
anticipated actions rather than actual maintenance interventions.
Lastly, the OMIn dataset~\cite{mealey2025trusted}, derived from \textit{Federal Aviation Administration} (FAA) aircraft incident reports, offers 100 manually annotated records, without a 
large-scale annotated corpus.

To the best of our knowledge, these are the only public annotated datasets on CPS fault diagnosis; however, their constraints underscore the need for an annotated dataset that avoids such limitations.
Therefore, we provide a large-scale corpus with fine-grained, well-separated entity annotations, detailed in Section~\ref{section3.1}. We opted to annotate the aircraft maintenance logbook provided by MaintNet~\cite{akhbardeh2020maintnet} because (i) its narrative structure and problem-action descriptions closely resemble the logbooks used in the two industrial CPS domains we collaborate with,  (ii) we identified two additional complementary public artifacts for the aircraft, troubleshooting manuals~\cite{ref_LycomingManual} and part catalog~\cite{ref_LycomingPartsManual}, helping to provide a more comprehensive view for fault diagnosis, and (iii) this dataset avoids the limitations observed in MaintIE and CFDK. 


\subsection{Knowledge Graphs for CPS Fault Diagnosis.}
We conducted a literature review of KGs constructed for fault diagnosis in CPSs, and Table~\ref{tab:kg_datasets_summary} summarises the key characteristics of their input datasets as well as the resulting KGs.
Across these works, most KGs are built from private or partially accessible datasets, schema governance is inconsistently applied, triple-level provenance is almost always absent, and KG size is seldom reported. Only one work, KEO~\cite{Ai2025KEOKE}, releases a KG based on public data.

\begin{table}[!t]
\centering
\renewcommand{\arraystretch}{1.4}
\setlength{\tabcolsep}{4pt}
\scriptsize
\caption{Summary of input datasets and constructed KGs for fault diagnosis.}
\label{tab:kg_datasets_summary}

\resizebox{\textwidth}{!}{%
\begin{tabular}{
  >{\raggedright\arraybackslash}p{4.0cm}|
  >{\raggedright\arraybackslash}p{1.4cm}|
  >{\centering\arraybackslash}p{1.7cm}|
  >{\centering\arraybackslash}p{1.7cm}|
  >{\centering\arraybackslash}p{1.6cm}|
  >{\centering\arraybackslash}p{1.6cm}}
\toprule
\textbf{Data Sources of KG} & 
\textbf{Public / Private} &
\textbf{KG Size} &
\textbf{KG Schema Gov.} &
\textbf{KG Triple Prov.} &
\textbf{KG Released} \\
\midrule

Aircraft engine faults (from maintenance records)~\cite{kong2024automated} &
Private & -- & \No  & \No  & \No  \\\hline

PDFs containing text and diagrams~\cite{li2022towards} &
Private & -- & \Yes & \No  & \No  \\\hline

FMECA, maintenance textbooks, diagnostic records, fault reports~\cite{Tang2023ExploringRO} &
Private & -- & \Yes & \No  & \No  \\\hline

Federal aviation administration (FAA) data and maintenance logbooks~\cite{Ai2025KEOKE} &
Public & <400 triples & \No  & \No  & \Yes \\\hline

Equipment fault databases~\cite{Xu2023ResearchOK} &
Private & -- & \No  & \No  & \No  \\\hline

System manuals and typical failure cases~\cite{Meng2023FaultKG} &
Private & -- & \Yes & \No  & \No  \\\hline

Robot transmission fault corpus (logs + expert sources)~\cite{Deng2022ResearchOE} &
Both & -- & \Yes & \No  & \No  \\\hline

Maintenance records and online data~\cite{Han2022ConstructionAE} &
Both & $>$42K triples & \No  & \No  & \No  \\\hline

Fault cases, research papers, operational plans~\cite{Wang2022ConstructionAA} &
Both & -- & \Yes & \No  & \No  \\\hline

\rowcolor[HTML]{F2F2F2}
\textbf{\akgam: Maintenance logbooks, troubleshooting manual, part catalog (Ours)} &
\textbf{Public} &
\textbf{$>$70K triples} &
\textbf{\Yes} &
\textbf{\Yes} &
\textbf{\Yes} \\
\bottomrule
\end{tabular}}
\end{table}

As shown in Table~\ref{tab:kg_datasets_summary}, prior diagnosis KGs generally lack triple-level provenance, 
an important prerequisite for traceability; schema adherence is limited and, where present, often not comprehensive; graph size is seldom reported; and public availability is the exception, with only one accessible KG. 
Our release addresses these gaps by publishing a provenance-enabled graph, adhering to a well-defined and more comprehensive schema, reporting detailed size statistics, and making the KG and accompanying resources publicly available.
To the best of our knowledge, KEO~\cite{Ai2025KEOKE} is the only existing work that leverages a CPS public fault diagnosis dataset to construct and release a KG. 
Their primary goal, however, is to improve question-answering performance of LLMs on domain-specific queries by enriching them with the KG. 
In their approach, they prompted LLMs to extract triples from a subset of the FAA dataset, built a weighted KG, and then used this KG to enhance the LLM’s query-answering capabilities. In contrast, our work adopts an ontology-governed approach to knowledge graph construction. 
We utilise a well-defined schema (detailed in Section 3.2) and employ extractors to populate the KG with provenance links to source evidence, ensuring transparency and traceability. 
Moreover, we integrate several data sources, resulting in a more comprehensive fault diagnosis KG.

None of the studies summarised in Table~\ref{tab:kg_datasets_summary} formulated competency questions for either the construction or the evaluation of the KG. 
While several works provided query interfaces, these are not equivalent to CQs. 
To our knowledge, only~\cite{Ai2025KEOKE} 
produced a query benchmark, generated and assessed via LLM prompting. 
In contrast, our queries are anchored in expert-curated, operationally meaningful, 
derived from data profiling and stakeholder requirements 
which guarantees that 
are answerable, safety-relevant, and aligned with practitioner expectations. This end-to-end design emphasises reliability and trustworthiness.

\section{Methodology}

\begin{figure}
\centering
\includegraphics[width=0.9\textwidth]{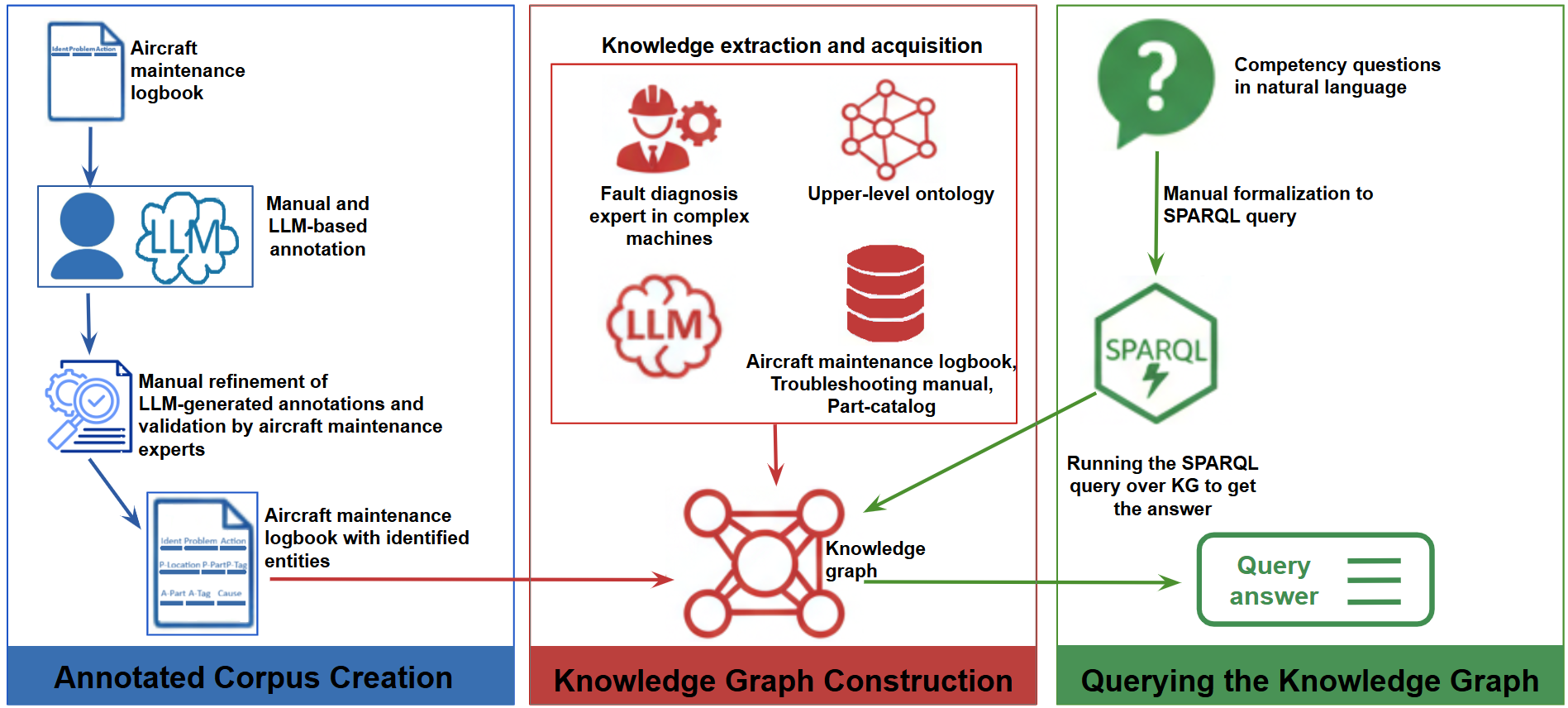}

\caption{Overview of the end-to-end pipeline comprising corpus annotation, knowledge-graph construction, and query-answering.} \label{pipelinefig}
\end{figure}

This section outlines the methodology used to construct \akgam, as summarised in Fig.~\ref{pipelinefig}. The figure distinguishes the three core components of our pipeline: (1) the annotated corpus, (2) the knowledge graph, and (3) the query-answering framework. The following subsections describe each component in detail.

\subsection{Annotated Corpus}
\label{section3.1}
\begin{figure}[H]
\centering
\includegraphics[width=0.9\textwidth]{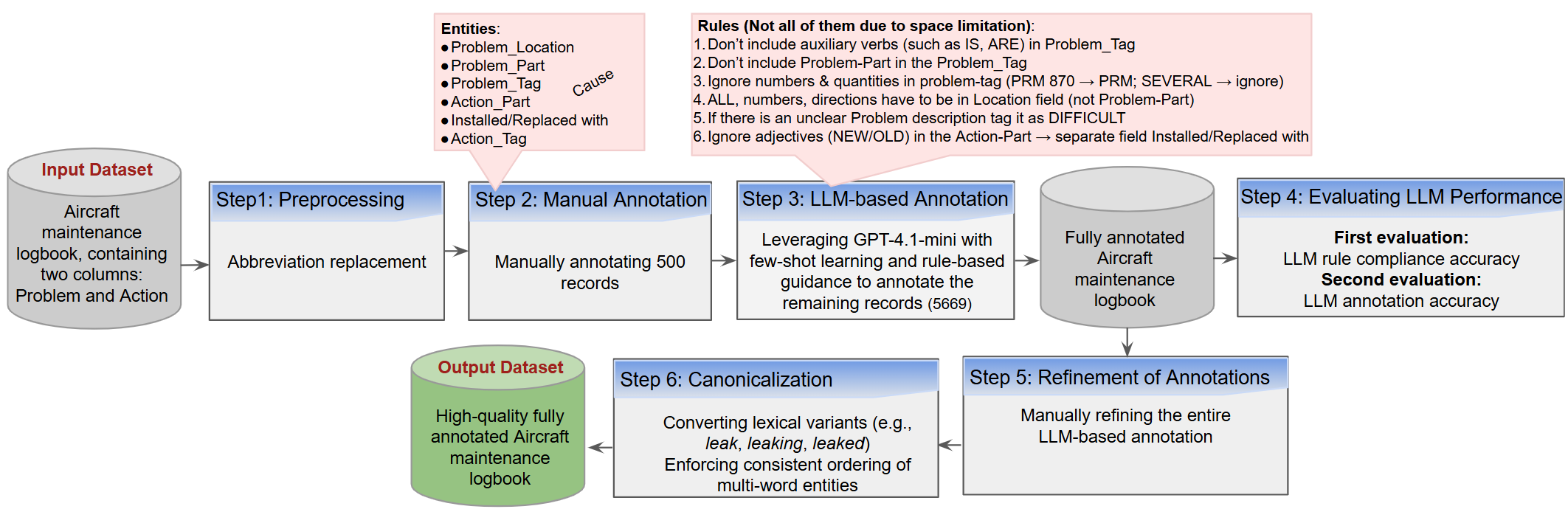}
\caption{Annotations pipeline.} \label{anno-pipelinefig}
\end{figure}

\sloppy
We construct an annotated corpus from real aircraft engine maintenance logbooks~\cite{akhbardeh2020maintnet}. 
Each record consists of an identifier, a free-text problem description, and the corresponding maintenance action. Fig.~\ref{anno-pipelinefig} illustrates the full pipeline used to construct the annotated corpus.

\textbf{\textit{Annotated Corpus Construction.}} Starting from the maintenance logbook, we first expanded domain-specific abbreviations to improve consistency and readability. 
We then manually annotated 500 records to establish a ground-truth dataset. To support KG construction, we extracted five diagnostic entities.

\noindent  
\textcolor{blue}{from each record: \emph{Problem\-Location}, \emph{Problem\-Part}, \emph{Problem\-Tag}, \emph{Action\-Part}, and \emph{Action\-Tag}.
These labels capture the essential information required for downstream semantic modelling. 
For illustration, the entry \texttt{R/H \#1 ROCKER COVERS ARE LEAKING} with action \texttt{REMOVED \& REPLACED INTAKE GASKET} yields the following 
\emph{Problem\-Location} = \texttt{R/H \#1}, \emph{Problem\-Part} = \texttt{ROCKER COVERS},
\emph{Problem\-Tag}= \texttt{LEAKING}, \emph{Action\-Part} = \texttt{INTAKE GASKET}, and \emph{Action\-Tag} = \texttt{REMOVED \& REPLACED} .
These annotated instances were subsequently used as ten-shot, in-context examples for GPT-4.1-mini, which was employed to annotate the remaining 5,669 records. 
We embedded a set of explicit rules into the prompt, such as excluding auxiliary verbs and quantifiers from the \emph{Problem-Tag}, to improve accuracy and consistency of the LLM.}

\textcolor{blue}{\textbf{\textit{Evaluation of the LLM's Performance in Annotations}}. We evaluated the performance of the LLM from two perspectives: (i) its adherence to the rules specified in the prompt, and (ii) its overall annotation quality. Due to space limitations, the detailed results are reported in the Appendix~\ref{appA}.
Regarding rule adherence, the model performed well in simpler cases such as correctly ignoring quantifiers like \texttt{MANY} in the phrase \texttt{MANY CRACKS}.
However, performance declined in more complex descriptions involving multiple terms. For instance, in cases such as \texttt{R/H LOWER CORNER BAFFLE}, where the rule specifies excluding directional indicators from the \emph{Problem-Part}.
For the general LLM annotation evaluation, we assessed three aspects for each entity: (i) hallucinations, where the model introduced words not present in the original description; (ii) missing entities, where relevant elements in the text were not extracted; and (iii) inconsistencies, where identical descriptions were annotated differently. 
The results in Table~\ref{tab:error_matrix} indicate that the main limitation of the LLM is not hallucination or missing entities, both of which remain relatively low, but inconsistency across outputs. Inconsistency rates are notably higher, suggesting that the model struggles to apply extraction uniformly.
In addition to these, we observed other types of errors, such as incorrect field assignments (e.g., a location labeled as a part or vice versa) and partially identified entities, where only a fragment of the entity was extracted.}

\textcolor{blue}{\textbf{\textit{Manual Refinement of the LLM Generated Annotations}}. We manually reviewed and corrected all annotations produced by the LLM to ensure the dataset meets a high standard of quality.
Subsequently, we applied text normalisation, such as merging morphological variants (e.g., leak, leaking, leaked)  and harmonising word order (e.g., oil leak vs. leaking oil), to obtain a coherent and high-quality corpus.} 

\subsection{Aircraft Knowledge Graph Construction}
\label{sec3.2}
First, we describe the construction of the KG, building on the ZORRO ontology~\cite{pour2024knowledge,ref_Naghdipour2024} and integrating three complementary information sources: documented datasets, LLM-generated knowledge, and domain-expert validation.

\vspace{1mm}
\noindent\textbf{ZORRO Schema Construction.}
The KG is governed by the ZORRO upper-level ontology, a framework we previously introduced in preliminary form in~\cite{pour2024knowledge,ref_Naghdipour2024}. \textcolor{blue}{A corresponding illustration is provided in Appendix~\ref{Upper-level-ontology}(Fig.~\ref{fig:ont})}.
ZORRO was developed through:
(i) systematic analysis of public and private fault diagnosis datasets, (ii) consultations with domain experts from two industrial partners, and (iii) a comprehensive review of maintenance ontologies, including ROMAIN~\cite{Karray2019ROMAINTA}, IDO~\cite{ISO15926}, and IOF-Maint~\cite{Hodkiewicz2024IofmaintM}, as summarised in~\cite{Sapel2024ARA}.

\begin{figure}[tb]
\includegraphics[width=\textwidth]{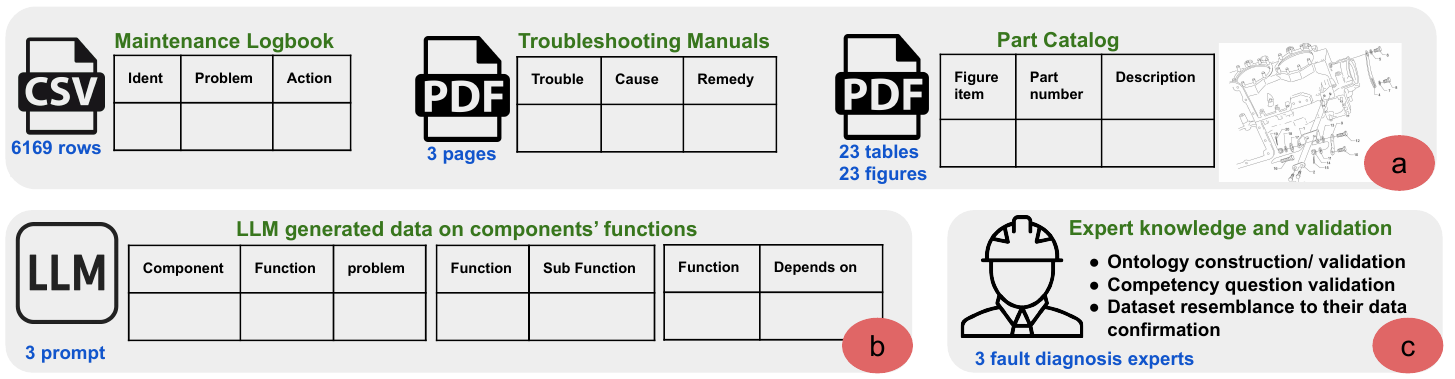}
\caption{Inputs to the fault‑diagnosis KG construction including a) documented datasets, b) LLM generated data, c) domain‑expert knowledge and validation} \label{fig1}
\end{figure}

ZORRO captures components, functions, problems, causes, actions, and—critically—the dependency structure between functions, which is central for fault propagation reasoning.
This distinguishes it from prior fault-diagnosis KGs~\cite{ref_Chen2023,ref_Chen2022,Deng2022ResearchOE,ref_Tang2023,Wang2022ConstructionAA,Zhou2022LeveragingOC,Yang2020SteamTurbine}, which typically focus on operational entities but omit function dependencies.
Likewise, KG approaches relying solely on design artifacts~\cite{ref_vanGerwen2024} neglect evidence emerging from real maintenance logs.
Because true causes often manifest empirically rather than structurally. 
These gaps motivate the design of ZORRO as a comprehensive fault-diagnosis ontology, integrating both design-time and operation-time perspectives.
\vspace{1mm}
\noindent\textbf{Datasets.}
To construct the fault-diagnosis KG, as illustrated in Fig.~\ref{fig1}, we integrate three complementary inputs, including documented datasets, LLM-generated functional knowledge, and industrial expert feedback.

\paragraph{{\textbf{Documented Datasets.}}}
We employ three 
sources of aircraft engine maintenance information: the \textit{Maintenance Logbook}, the \textit{Troubleshooting Manual}, and the \textit{Parts Catalog}. Each contributes a different perspective on the underlying system: operational (maintenance logs), diagnostic (troubleshooting knowledge), and structural (component hierarchy). Together, these provide the 
grounding for the KG.
Fig.~\ref{fig1} summarizes the format, content, and size of all datasets.

The Maintenance Logbook~\cite{akhbardeh2020maintnet} contains 6{,}169 engine maintenance records (CSV), each consisting of \texttt{Ident}, \texttt{Problem}, and \texttt{Action} fields. The problem and action phrases describe observed malfunctions and the corrective actions taken, respectively, and form the basis for extracting \emph{Problem\-Tag}, \emph{Faulty\-Part}, \emph{Location}, \emph{Action\-Tag}, and \emph{Action\-Part}. These structured annotations later populate the KG with problem--action links derived from real operational evidence. \textcolor{blue}{Therefore, the KG includes both the original instances in the maintenance logbook and the entities identified in the annotated corpus.} Instances are first created directly from the logbook descriptions. The annotated corpus is then used to semantically enrich these instances by linking them to the appropriate ontology classes.  

The Troubleshooting Manual~\cite{ref_LycomingManual} provides complementary diagnostic information. It comprises a three-column table (\texttt{Trouble, Cause, Remedy}) covering common faults, frequently with multiple alternative causes and remedies. This allows the KG to capture one-to-many diagnostic relationships and model ambiguity inherent in maintenance reasoning.
The Parts Catalog~\cite{ref_LycomingPartsManual} encodes the engine's structural hierarchy across 23 figures and 23 associated tables. Each table lists \texttt{Figure Item}, \texttt{Part Number}, and \texttt{Description}, enabling the KG to represent component decomposition (e.g., \texttt{hasPart}), assemblies, and parent--child relations essential for localisation and failure-propagation queries.


\paragraph{\textbf{LLM-generated Functional Knowledge.}}
As no public dataset describes the functional behaviour of aircraft engine components, we prompted an LLM to extract: (i) component functions, (ii) function--function dependencies, and (iii) functional groupings. 
To reduce hallucinations, all prompts were grounded in the Troubleshooting Manual and the Parts Catalog, \textcolor{blue}{ which constrain the generation and reduce the likelihood of spurious functions. So it is considered as a best-effort to support exploration and querying.} 
This step populates the \textit{Function} and \textit{dependsOn} layers of the ontology, which are essential for system-level reasoning but absent in existing public datasets.

\paragraph{\textbf{Industrial Expert Involvement.}}
Three domain experts from two CPS manufacturers participated throughout the study, providing continuous feedback to ensure the reliability and practical relevance of the ontology and datasets. Their involvement aligned the ontology’s conceptual structure with real-world system behavior and verified that the defined entities, relations, and hierarchies accurately reflect the information needs of CPS fault diagnosis. The experts also vetted the competency questions used for ontology development and KG evaluation, and audited the three aforementioned datasets, confirming their resemblance with the maintenance documentation used within their respective organizations.

\subsubsection{Data Integration and Ontology-Guided Instantiation.}

\begin{figure}[tb]
    \centering
    \includegraphics[width=\textwidth]{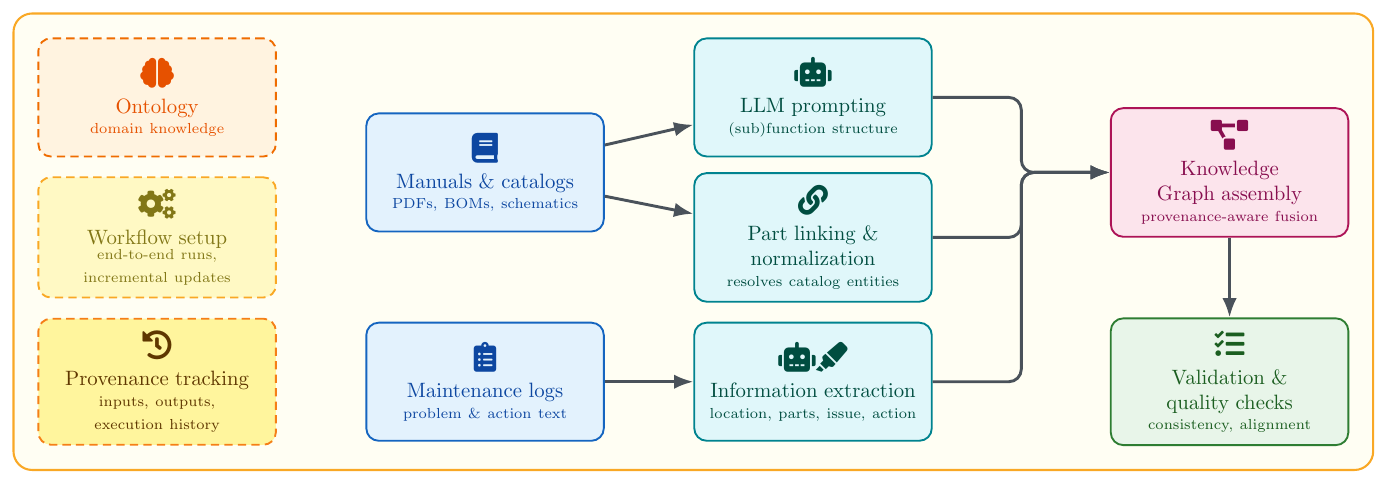}
    \caption{Knowledge graph construction pipeline. 
    Yellow/Orange: ontology and provenance-aware workflow system. Blue: inputs. Cyan: extraction and linking. Red: constructed KG. Green: validation and query checks. }
    \label{fig:xg}
\end{figure}

Fig.~\ref{fig:xg} provides an overview of the pipeline.
We distinguish four stages: (i) preparation of structured and unstructured inputs,
(ii) extraction and normalisation of entities, (iii) entity linking, and (iv) ontology-guided graph assembly with provenance.

\paragraph{\textbf{Preparation of Structured and Unstructured Sources.}}
The troubleshooting manual and parts catalog are structured documents.
They require no linguistic parsing but do require table extraction, unit normalisation, and standardisation of part identifiers.
During ingestion, we harmonise typographic inconsistencies (e.g., hyphenation, spacing), normalise part names to canonical forms, and reconstruct hierarchical relations such as figure–section–item groupings.
These normalised structures map directly to ZORRO classes 
and supply the backbone for the KG’s component hierarchy and diagnostic relations.

Logbook entries are free-text and required more extensive preparation.
Section~\ref{section3.1} described how these entries were processed.


\paragraph{\textbf{Extraction and Modelling.}}
As described in Section~\ref{section3.1}, each logbook entry yields five extracted entities: \textit{problem type}, \textit{faulty component}, \textit{location}, \textit{action type}, and \textit{action part}.
These entities are instantiated directly in the KG under the corresponding classes in ZORRO ontology.
For example, the description ``\#3 rocker cover gasket is leaking'' is modelled as:\vspace{-2mm}
\begin{center}
\texttt{(problem100012, rdf:type, LeakingProblem)}\\
\texttt{(problem100012, atLocation, Cylinder3)}\\
\texttt{(problem100012, involves, RockerCoverGasket)}    
\end{center}
Each generated triple is linked back to its originating logbook entry, ensuring traceability and supporting manual verification and error analysis.



\paragraph{\textbf{Entity Linking.}}


Entity linking (the linking and normalisation stage in Fig.~\ref{fig:xg}) aligns
free-text part mentions in the logbook with canonical components listed in the
parts catalog. 
This step is essential because logbook terminology is
highly variable---mechanics frequently use abbreviations (\texttt{cyl},
\texttt{assy}), shortened forms (\texttt{rocker cov}), or descriptive variants
(\texttt{intake line}, \texttt{oil pipe}) 
that do not appear verbatim in the catalog.


To address this variability, we adopt a two-tier strategy. 
At the candidate generation stage, each part mention is decomposed into a root term (e.g.,\texttt{gasket}) and an optional descriptor (e.g., \texttt{rocker
cover}). 
The root is lemmatised and expanded through a small, manually curated synonym set. All catalog components matching the enriched root are collected as candidates. We then compute similarity between the descriptor and catalog descriptions 
using TF-IDF~\cite{ref_TFIDF} vectoriser 
over section names, figure captions, and part descriptions. 
Scores are normalised to produce a ranked, weighted candidate set for each logbook mention.


From these weighted candidates, we derive a simplified semantic mapping in SKOS~\cite{ref_SKOS} format. 
High-confidence matches are expressed as \texttt{skos:exactMatch}, while
lower-confidence but plausible correspondences are encoded as
\texttt{skos:closeMatch} or \texttt{skos:broadMatch}. 
For example, the logbook mention \texttt{rocker cover gasket} typically yields a single high-scoring candidate, 
resulting in an \texttt{skos:exactMatch} to the catalog
entry \texttt{GASKET, Rocker Cover}.
Ambiguous cases (e.g., \texttt{oil line}) produce a weighted set with several plausible candidates, prompting the use of \texttt{skos:closeMatch}.

A small manual review was conducted to verify mapping correctness, and curated correspondences were promoted to ontology-level relations where appropriate.
This hybrid strategy balances automation with interpretability and ensures that downstream KG construction relies on stable, reusable mappings.

\paragraph{\textbf{Provenance.}}
Provenance is central to the design of \akgam: it supports reproducibility, enables auditing of extraction and linking decisions, and it also allows industrial partners to trace each KG assertion back to its original documents.
In our pipeline, provenance tracking (yellow in Fig.~\ref{fig:xg}) records each pipeline step and its products.
We capture provenance using PROV-O~\cite{ref_PROVO}, modeling every major pipeline step. 
Extraction, linking, assembly, and validation as a \texttt{prov:Activity},  
while datasets, intermediate artifacts, mappings, and KG exports are represented as \texttt{prov:Entity}. 
Software components and human curators are modelled as \texttt{prov:Agent}.
We record \texttt{prov:used}, \texttt{prov:wasGeneratedBy}, and \texttt{prov:wasDerivedFrom} links, together with stable identifiers, timestamps, tool and configuration metadata and checksums of source inputs. The workflow layer orchestrates full and incremental runs and ensures that execution history is captured consistently.
Mappings are additionally serialized as SSSOM~\cite{ref_SSSOM}, which provides a standardized table for correspondences (e.g., \texttt{subject\_id}, \texttt{object\_id}, \texttt{predicate\_id} such as \texttt{skos:exactMatch}, \texttt{mapping\_justification}, \texttt{confidence} or \texttt{mapping\_score}) along with Mapping Set metadata (license, version, creator, and provenance notes). 
We place each output and each mapping set in its own named graph; each such graph is described by a companion provenance record using PROV-O, enabling end-to-end traceability and selective (re)use or rollback of specific builds and mappings. Automated validation (green) runs on these named graphs and logs its results with the same provenance pattern.
Our provenance and mapping tools are additionally available as public resources.

\subsection{Querying the Aircraft KG via Competency Questions}
\label{sec:queryKGviaCQ}
To assess whether the constructed KG satisfies the \textit{Competency Questions} (CQs) formulated during ontology development, 
we translate each CQ into one or more SPARQL query templates. 
We then executed these SPARQL queries over the final GraphDB instance.
This evaluation covers both (i) statistical queries derived from the integrated logbook data and (ii) 
diagnostic queries that exploit the functional and structural relations encoded in the ZORRO ontology.

The CQs were formulated through analysis of the source documents, discussions with domain experts, and an assessment of the information needs of real diagnostic workflows.
They serve not merely as example queries, but as a formal requirement specification: they guided the ontology design, informed data population choices, and ultimately provide the benchmark for assessing the KG’s retrieval and reasoning capabilities.

Our defined competency questions, as detailed in Table~\ref{tab:query_categorization}, are categorized along two primary dimensions: \textit{query type} and \textit{query complexity}. Firstly, questions are grouped by their type into \textit{Fault Diagnosis Queries} and \textit{Statistical Queries}. 
This distinction highlights the dual role of our KG: both as a robust repository for specific diagnostic information (e.g., identifying causes, 
exploring functional dependencies, or understanding component relationships) and as an analytical tool for aggregate insights (e.g., identifying frequent problems or critical systems). 
This dual capability is particularly valuable in maintenance scenarios, where both granular root-cause analysis and high-level trend identification are essential.
Secondly, the Query Complexity dimension further refines these categories into \textit{Direct lookup or one-hop reasoning} and \textit{Multi-hop reasoning, aggregation, or combining multiple relations}. 
The direct lookup queries assess the basic retrieval of explicit facts, such as identifying the direct cause of a problem or the components within an assembly. 
Crucially, the multi-hop reasoning queries underscore the advanced inferential capabilities of our KG. 
These questions, like \textit{Which functions depend directly or indirectly on function X?} or \textit{Which problems share the same cause?}, necessitate traversing multiple relationships and paths within the graph. This multi-hop capability is paramount for uncovering deeper causal chains, understanding complex system interdependencies, moving beyond superficial diagnosis. Furthermore, the inclusion of statistical queries (also typically requiring multi-hop traversal and aggregation) demonstrates the KG's ability to support data-driven decision-making, allowing users to identify patterns, frequencies, and critical areas, such as the \textit{top 10 frequent problematic parts.} 
Together, these structured CQs 
provide a clear roadmap for assessing the completeness, consistency, and practical value of the KG in addressing fault.

\begin{table}[!t]
\centering
\renewcommand{\arraystretch}{1.35}
\caption{Categorization of Competency Questions}
\label{tab:query_categorization}
\scriptsize
\resizebox{\textwidth}{!}{
\begin{tabular}{
  >{\raggedright\arraybackslash}p{2.7cm} |
  >{\raggedright\arraybackslash}p{3.0cm} |
  >{\raggedright\arraybackslash}p{7.6cm}
}
\toprule
\textbf{Query Type} & \textbf{Query Complexity} & \textbf{Example Queries} \\
\midrule

\multirow{12}{*}{\centering\parbox{2.6cm}{\centering Fault diagnosis\\queries}} 
& \multirow{12}{*}{\centering\parbox{3.2cm}{\centering Direct lookup or\\one-hop reasoning}} 
& What is the cause of the given problem X? \\
& & What is the solution for the given problem X? \\
& & What is the function of component X (assembly/system)? \\
& & What functions does function X depend on? \\
& & For which parts can problem type X occur? \\
& & Which action types are taken for problem type X in part Y? \\
& & Which problem types can occur in part X? \\
& & Part X is part of which assemblies? \\
& & Which components implement function X? \\
& & Which parts are contained in assembly X? \\
& & In which system is assembly X located? \\
& & Which problems are associated with location X? \\

\cline{2-3}

& \multirow{4}{*}{\centering\parbox{3.2cm}{\centering Multi-hop reasoning,\\aggregation, or multi-relation\\combination}}
& Which problems share the same cause? \\
& & Which functions depend on function X (directly or indirectly)? \\
& & For a system X, what are all dependent functions? \\
& & Which systems are most critical (failures propagate the most)? \\

\midrule

\multirow{7}{*}{\parbox{2.6cm}{\centering Statistical\\queries}}
& \multirow{7}{*}{\centering\parbox{3.2cm}{\centering Multi-hop reasoning,\\aggregation, or multi-relation\\combination}}
& What are the top 10 most frequent problem types? \\
& & What actions are taken to solve problem X at location Y? \\
& & What is the frequency of problem type X? \\
& & What are the top 10 most problematic parts? \\
& & What are the frequencies of all problem types at each location? \\
& & What are the top 10 most frequent problem descriptions and action descriptions? \\
& & What is the frequency of problem X at location Y? \\

\bottomrule
\end{tabular}}
\end{table}

\begin{figure}[htb]
    \centering

    \begin{subfigure}[t]{0.49\textwidth}
        \centering
        \includegraphics[width=\linewidth,trim=5pt 0pt 0pt 0pt,clip]{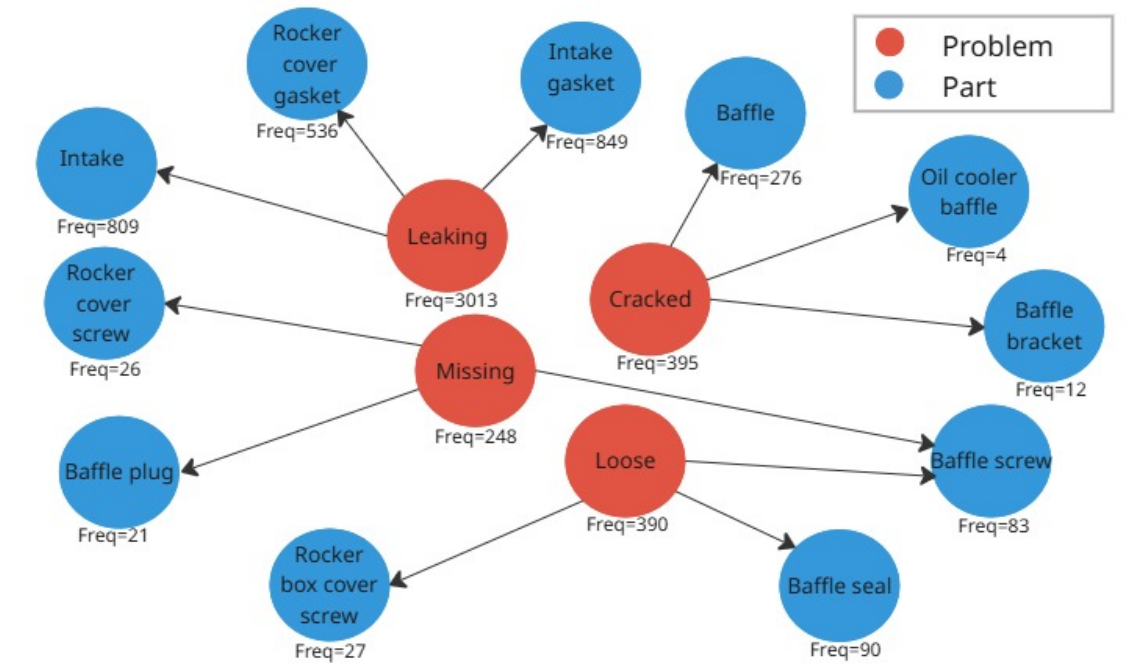}
        \caption{Statistical CQ: top four problem types and three most frequently associated parts.}
        \label{fig:a}
    \end{subfigure}%
    \hfill%
    \begin{subfigure}[t]{0.49\textwidth}
        \centering
        \includegraphics[width=\linewidth,trim=5pt 0pt 0pt 0pt,clip]{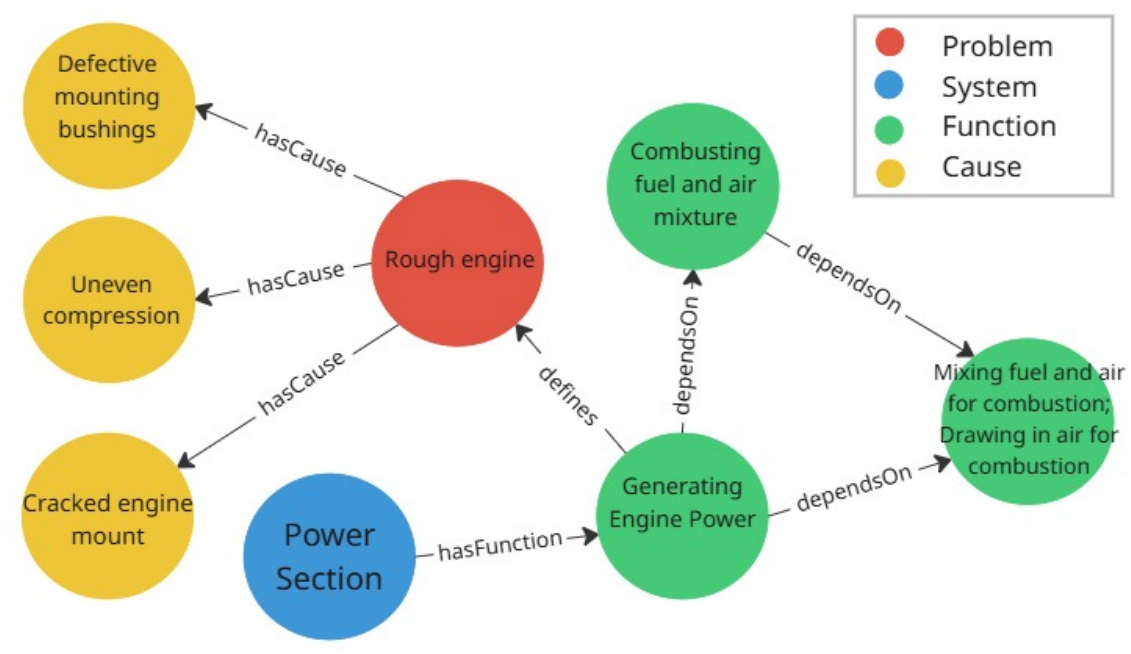}
        \caption{Diagnostic CQ: causes and functional dependencies for ``Rough engine'' problem.}
        \label{fig:b}
    \end{subfigure}

    \caption{Representative outputs of CQ-derived SPARQL queries. 
    }
    \label{fig:twofigs}
\end{figure}

\paragraph{\textbf{Example.}}
To demonstrate that the aircraft KG can effectively answer the competency questions translated into SPARQL (Section~\ref{sec:queryKGviaCQ}), we executed the full set of queries using the \texttt{SPARQLWrapper}~\cite{ref_SPARQLWrapper} Python library over our GraphDB instance. 
Fig.~\ref{fig:twofigs} illustrates the outputs of two representative CQ-derived query types.
Fig.~\ref{fig:a} shows a statistical CQ: identifying the four most frequent problem types and the three components most commonly associated with each. 
Although frequency values are not explicitly stored in the KG, they are computed dynamically using SPARQL aggregation and then visualized. 
This demonstrates that the KG supports analytical summaries. 
Fig.~\ref{fig:b} visualizes a multi-hop diagnostic CQ. 
For the problem 
\textit{Rough Engine}, the query retrieves its documented causes, the defining function, the component responsible for performing that function, and the upstream functions on which it depends. 
This structured diagnostic 
helps engineers trace not only direct causes but also deeper functional dependencies—an important capability when immediate fixes do not resolve the underlying issue.

\section{LLM Evaluation}

\textcolor{blue}{In the evaluation, we intend to demonstrate the usefulness and correctness of the AKGAM 
graph in answering the defined CQs. In the absence of established evaluation frameworks for fault-diagnosis KGs, we use an LLM-based baseline reflecting current practice.}
We evaluate a LLM (\texttt{gpt-5-nano}) on fault diagnosis competency questions by asking it to answer directly from \akgam. For each question, a SPARQL query provides a gold-standard answer set.
The \texttt{gpt-5-nano} is prompted with RDF context in turtle format (a subset without logbook extractions to conform to LLM context size) and instructed to return a tabular answer aligned with the SPARQL projection. We study two context regimes: the entire documentation-backed graph (full-graph) and a compact, question-conditioned subgraph that focuses on the local neighbourhood of entities implicated by the question. This design probes whether focusing the context around relevant entities improves the model’s ability to retrieve and assemble answers from structured, in-context RDF without relying on external knowledge.

To compare model outputs with gold answers, we normalise predicted values to canonical identifiers. Predicted IRIs, CURIEs, and label strings are mapped to corresponding resources in the graph when unambiguous, mitigating spurious mismatches due to formatting (e.g., label text versus IRI local names). 
The evaluation operates on sets of canonicalised tuples aligned with the SPARQL projection, ensuring comparability across both context regimes.

We report per-question precision, recall, and F1, and compute macro-averages across questions and micro-averages over pooled predictions to capture both an equal-weighted view of question-level performance and an instance-weighted view of overall retrieval fidelity.

Summary macro- and micro-averaged metrics for the two context regimes are reported in Table~\ref{tab:summary-metrics}. Gains are broad and pronounced on questions grounded in explicit, localised structure. Several reach F1 near or at 1.00 with subgraphs, while selected examples and remaining challenges are detailed in Table~\ref{tab:selected-f1}. However, challenging cases remain (pairs of problems sharing the same cause and a bidirectional dependency queries) which still exhibit very low or zero F1 under subgraphs, indicating lingering sensitivity to many-to-many joins and sparse or non-uniform documentation links.

\begin{figure}[t]
\centering
\footnotesize
\begin{subfigure}[t]{0.48\linewidth}
\centering
\footnotesize
\caption{Summary precision, recall, and F1 for both experimental contexts.}
\label{tab:summary-metrics}
\begin{tabular}{l | c | c}
\toprule
\textbf{Metric}   & \textbf{Full-graph} & \textbf{Subgraph} \\
\midrule
Macro P  & 0.38 & 0.75 \\
Macro R  & 0.25 & 0.60 \\
Macro F1 & 0.27 & 0.64 \\
Micro P  & 0.33 & 0.60 \\
Micro R  & 0.11 & 0.26 \\
Micro F1 & 0.16 & 0.37 \\
\bottomrule
\end{tabular}
\end{subfigure}
\hfill
\setlength\tabcolsep{5pt}
\begin{subfigure}[t]{0.48\linewidth}
\centering
\footnotesize
\caption{Selected per-question F1 scores (subgraph context).}
\label{tab:selected-f1}
\footnotesize
\begin{tabular}{p{0.78\linewidth} | c}
\toprule
\textbf{Question (abridged)} & \textbf{F1} \\
\midrule
Parts of (assembly X) & 0.86 \\
Assemblies including part X & 0.67 \\
Transitive dependencies of system X & 0.46 \\
\bottomrule
\end{tabular}
\end{subfigure}

\end{figure}

The comparison indicates that question-conditioned subgraphs reduce distractors and spurious joins, yielding large improvements in both precision and recall for well-supported, structurally local questions. The canonicalisation step consistently curbs false negatives from benign formatting differences, but cannot compensate for absent or ambiguous graph content. The persistent gap between macro and micro scores shows that high-cardinality aggregations and global dependency patterns remain challenging. Overall, the results suggest that focusing RDF context via compact, question-specific subgraphs is simple and effective for LLM-based retrieval over knowledge graphs, while further gains likely require strengthening documentation-derived links (particularly for causes and transitive dependencies) and refining instructions for complex, many-to-many joins.

\section{Resource Availability, Reusability, and Maintenance}

All resources 
are publicly available in our GitHub repository at \url{https://github.com/kai-vu/zorro}. In addition, a 
web-based interface \url{https://kai-vu.github.io/zorro/query.html} supports interactive querying of the KG and execution of CQs without requiring a SPARQL endpoint, offering ready-to-run SPARQL queries and allowing users to create their own.
Furthermore, the draft ontology specification is published online for community feedback, supporting transparency, reproducibility, and reuse \url{https://w3id.org/ZorroOntology}.
We will continue research in the maintenance domain, publishing follow-up studies and updates; each release will be archived for 
access and reproducibility. We invite contributions via GitHub—forks and pull requests.

\section{Conclusion}
We presented AKGAM, a fully open, ontology-governed and provenance-rich KG for fault diagnosis in cyber-physical systems  together with a manually verified, LLM-assisted annotated corpus suitable for KG population and ontology comparison,  and a set of competency questions that formalize real diagnostic and troubleshooting workflows. Through our empirical evaluation, we demonstrated how AKGAM supports transparent benchmarking of KG-centric methods and enables meaningful comparison with KG-augmented LLM baselines. By releasing all datasets, scripts, SPARQL templates, and the interactive CQ execution interface, we provide a reproducible foundation for future research.
\textcolor{blue}{Moreover, we will continue research on improving KG–LLM integration by augmenting the LLM with the most relevant subgraph to the query.}


\begin{credits}
\subsubsection{\ackname} This publication is part of the project ZORRO with project number KICH1.ST02.21.003 of the research programme Key Enabling Technologies (KIC) which is (partly) financed by the Dutch Research Council (NWO). The authors extend their heartfelt thanks to Dr. Godfried Webers from Philips Healthcare manufacture and Dr. Peter Kruizinga from Canon Producting Printing for their valuable support and feedback on this work.

\end{credits}
%
%
%
%

\bibliographystyle{plain}
\bibliography{refs}

\newpage
\appendix
\appendix
\section{LLM Annotation Evaluations }
\label{appA}

In this section, we provide the result of LLM performance in identifying the defined entities from the text descriptions in the maintenance logbook. 

Table~\ref{tab:rule_check} presents the results of evaluating the performance of the LLM (gpt-4.1mini) in adhering to the rules specified in the prompt during the extraction of entities from problem and action textual descriptions. In this table, there is only one example per rule, however, in the prompt, we have provided more examples for the LLM.

Table~\ref{tab:error_matrix} shows the result of LLM performance in correctly identifying the defined entity from the text.
That includes the percentage of hallucination, missing field, and inconsistency.

\begin{table}[H]
\centering
\caption{LLM performance in adhering to prompt rules}
\label{tab:rule_check}

\renewcommand{\arraystretch}{1.32}

\resizebox{\textwidth}{!}{
\begin{tabular}{
  p{6.9cm}|
  p{5.0cm}|
  >{\centering\arraybackslash}p{1.4cm}|
  >{\centering\arraybackslash}p{1.7cm}
}
\toprule
\textbf{Rule} &
\textbf{Example Snippet} &

\textbf{Count} &
\textbf{Error (\%)} \\
\midrule

Ignore adjectives (NEW/OLD) in the Action\-Part &
INSTALLED \textbf{NEW} ENGINE BAFFLE PLUGS  &
634 &
0.16 
 \\
\hline

Don’t include auxiliary verbs (such as IS, ARE) &
INTAKE \textbf{IS} LEAKING &
1099 &
0.00 \\
\hline

Don't include directions ``FRONT, REAR, BACK, TOP, LEFT, RIGHT, SIDE, HEAD, NEAR, ABOVE, FORWARD, AFT, L/H, R/H'' in the Problem-part.
 &
\textbf{FRONT} BAFFLE SEAL LOOSE &
2612 &
1.23
 \\
\hline

Don't include location numbers in the problem-part &
REPLACED \textbf{$\#2 \& 4$} GASKETS &
4343 &
0.16 
 \\
\hline
Don't include term ALL in the in the problem-part &
All SCREWS ARE MISSING &
105 &
0.00 
 \\
\hline
 Use only the main term for Problem\-Tag, no attribute of a condition or fault. For example, exclude terms such as IRRATICALLY, SEVERAL, LOW, HIGH, MULTIPLE, TOO, SOME, A LOT. Also exclude numbers in the Problem\-Tag such as COMPRESSION 2309 &
ENGINE IDLES VERY IRRATICALLY BELOW 1150 RPM &
525 &
4.65 
 \\
\hline

If the problem description is incomplete or unclear, mark TYPE as “DIFFICULT” and leave its corresponding annotation field empty&
COOLING BAFFLE ATTACHMENT BRACKET, BEHIND OIL FILL TUBE, IS &
\begin{tabular}{@{}c@{}} 198\\ 5470 \end{tabular} &
\begin{tabular}{@{}c@{}} 11.11\footnotemark[1]\\ 1.95 \footnotemark[2]\end{tabular}
 \\

\bottomrule
\end{tabular}
}
\end{table}

\footnotetext[1]{Where the LLM fails to adhere to the rule (false negative)}
\footnotetext[2]{Where the LLM incorrectly applies the rule (false positive)}

\begin{table}[th]
\centering
\caption{LLM performance in identifying the correct entity from the textual description}
\label{tab:error_matrix}

\renewcommand{\arraystretch}{1.3}

\resizebox{\textwidth}{!}{
\begin{tabular}{
l|
S[table-format=2.2]|
S[table-format=2.2]|
S[table-format=2.2]|
S[table-format=2.2]|
S[table-format=2.2]
}

\toprule

\textbf{Entity/ Error Type} &
\textbf{Location entities} &
\textbf{Problem-Part entities} &
\textbf{Problem-Tag entities} &
\textbf{Action-Part entities} &
\textbf{Action-Tag entities} \\
\midrule

Hallucination   & 0.04  & 0.09  & 0.18  & 0.02  & 0.05 \\
Missing Field    & 0.00 & 0.02& 1.35 & 0.65 & 0.25 \\
Inconsistency (column level)    & 17.60 & 18.49 & 10.94 & 9.88 & 15.90 \\
Inconsistency (record level)    & 13.59 & 15.10 & 8.81 & 15.40 & 11.05 \\
\bottomrule

\end{tabular}}
\end{table}


\section{Upper-level Ontology}
\label{Upper-level-ontology}
Zorro ontology captures the core concepts and relationships required to support efficient fault diagnosis. It models the structural hierarchy of components, represents system functions together with their functional dependencies, and captures operational entities such as problems, causes, and actions. It also encodes empirical links between problems, causes, and corrective actions observed in maintenance documentation. These choices allow ZORRO to serve as the semantic backbone for constructing our KG, ensuring consistency across heterogeneous data sources and enabling richer diagnostic reasoning than existing fault-diagnosis knowledge graphs.

\begin{figure}[H]
    \centering
    \includegraphics[width=\textwidth]{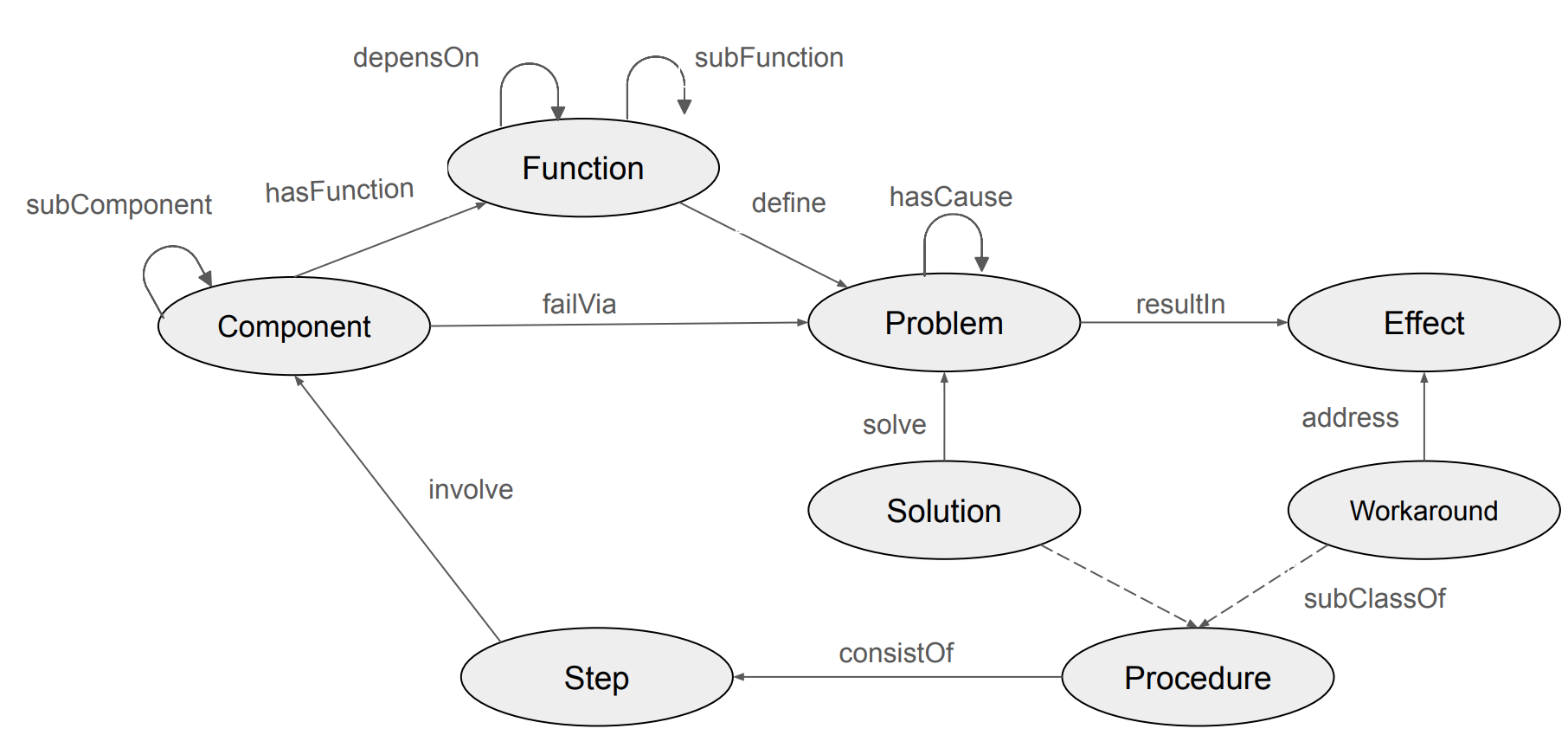}
    \caption{Upper-level ontology}
    \label{fig:ont}
\end{figure}


\section{All the LLM Prompts that has been used in this paper}

\label{LLM prompts}

\textbf{Annotation Related Prompt}. 
You are an expert in aircraft maintenance log analysis.
Your main goal: **Follow the few-shot examples** as the primary guide for annotation style and consistency.
However, also **consider the following refinements** to improve accuracy and consistency without changing the structure.

\noindent\textbf{Functional Information Generation Prompt}. Given the following description of o-320 aircraft engine, and the list of systems and assemblies, output two tables, one for the systems and one for the assemblies, both with two columns: the name of the system/assembly and its function. Use short verb phrases for each function. Write the tables yourself, do not program them.
Which systems and assemblies depend on each other for functioning? Ouput two tables, one for the systems and one for the assemblies, both with two columns: the name of the system/assembly and which systems/assemblies they depend on. Separate multiple systems / assemblies by semicolon. Furthermore, for the following problems, create a table of which system or assembly they are related to, and which function of that system or assembly is failing due to the problem.
\end{document}